\documentclass[preprint,11pt]{elsarticle}
\usepackage[a4paper,margin=2cm]{geometry}
\usepackage[T1]{fontenc}
\usepackage[utf8]{inputenc}
\usepackage{lmodern}
\usepackage{amsmath,amssymb,amsthm}
\usepackage{graphicx}
\usepackage{xcolor}
\usepackage{enumitem}
\usepackage{booktabs}
\usepackage{array}
\usepackage[framemethod=default]{mdframed}
\usepackage[mathlines]{lineno}
\usepackage[hidelinks]{hyperref}
\biboptions{sort&compress}

\allowdisplaybreaks
\newtheorem{theorem}{Theorem}[section]
\newtheorem{lemma}[theorem]{Lemma}
\newtheorem{proposition}[theorem]{Proposition}
\newtheorem{corollary}[theorem]{Corollary}

\theoremstyle{definition}

\newmdenv[nobreak=true,linewidth=0.5pt,innerleftmargin=7pt,innerrightmargin=7pt,innertopmargin=6pt,innerbottommargin=6pt,skipabove=9pt,skipbelow=9pt]{framedbox}

\let\oldtextsc\textsc
\renewcommand{\textsc}[1]{\textup{\oldtextsc{#1}}}
\newcommand{\BCC}{\textsc{Boxes Class Cover}}
\newcommand{\OPT}{\mathrm{OPT}}
\newcommand{\bb}{\operatorname{bb}}
\newcommand{\R}{\mathbb{R}}
\newcommand{\calA}{\mathcal{A}}

\journal{Journal of Computer and System Sciences}

\begin{document}

\begin{frontmatter}

\title{Parameterized Complexity of Boxes Class Cover}

\author[utem]{Luis H. Herrera\corref{cor1}}
\ead{luis.herrerab@utem.cl}
\ead[url]{https://orcid.org/0000-0001-7338-7611}
\cortext[cor1]{Corresponding author.}

\author[usach]{Pablo Pérez-Lantero}
\ead{pablo.perez.l@usach.cl}
\ead[url]{https://orcid.org/0000-0002-8703-8970}

\affiliation[utem]{organization={Departamento de Informática y Computación, Universidad Tecnológica Metropolitana},
  addressline={José Pedro Alessandri 1242, Ñuñoa},
  postcode={7800002},
  city={Santiago},
  country={Chile}}
\affiliation[usach]{organization={Departamento de Matemática y Ciencia de la Computación, Universidad de Santiago de Chile (USACH)},
  addressline={Las Sophoras 173},
  city={Santiago},
  country={Chile}}

\begin{abstract}
Given finite sets $R$ and $B$ of red and blue points in $\R^d$ and an integer $k$, the \BCC{} problem asks whether $k$ axis-aligned boxes without red points can cover $B$. Bereg et al.\ showed that it is NP-hard in the plane. For fixed $d$ and $k$, trying all $k$-tuples of combinatorially different boxes solves it in $n^{O(dk)}$ time.

We show that, parameterized by $k$, the problem is W[1]-complete in every fixed dimension $d\ge2$, even for integer points in general position. Moreover, an $f(k)\,n^{o(k)}$ algorithm for it would give a $g(k')\,N^{o(k')}$ algorithm for \textsc{Clique} on $N$ vertices with clique size $k'$; unless one exists, the running time above is essentially optimal. In the plane, this holds even if the input includes a cover by $k+1$ boxes and $k$ blue points no two of which fit in a box without red points. Our reduction from \textsc{Grid Tiling} uses a ring of blue points that four boxes can cover in only a prescribed number of ways. Red points around the ring control how far each box can be extended; this is how a box reads the stored value. Building on a result of Boros, Ricca, and Spinelli, we also bring every planar instance into general position with one point per blue point and three per red point, preserving every set of blue points that fits in a box without red points.
\end{abstract}

\begin{keyword}
computational geometry \sep parameterized complexity \sep class cover \sep boxes \sep W[1]-hardness \sep Grid Tiling
\end{keyword}

\end{frontmatter}

%\linenumbers

\section{Introduction}\label{sec:intro}

Let $R$ and $B$ be two disjoint finite sets of points in $\R^d$, the \emph{red} and the \emph{blue} points. A \emph{box} of $\R^d$ is a product of $d$ closed intervals of positive length. For a family $\calA=(A_1,\dots,A_k)$ of boxes, not necessarily distinct, we write $\bigcup\calA=A_1\cup\dots\cup A_k$. We study the following problem.

\begin{framedbox}
\textsc{Boxes Class Cover}\\[3pt]
\textbf{Input:} Disjoint finite sets $R,B\subset\mathbb{Q}^d$ and an integer $k\ge1$.\\
\textbf{Parameter:} $k$.\\
\textbf{Question:} Is there a family $\calA$ of $k$ boxes such that $B\subseteq\bigcup\calA$ and no box of $\calA$ contains a point of $R$?
\end{framedbox}

We write $n=|R|+|B|$, and $\OPT(R,B)$ for the minimum number of boxes.

The \emph{class cover problem} was introduced by Cannon and Cowen~\cite{CannonCowen04}. We are given points of two classes, and we want to cover one class with few simple objects that avoid the other class. The problem comes from the classification of high-dimensional data~\cite{CowenPriebe97}, and its solutions have been used to build classifiers in pattern recognition~\cite{PriebeEtAl03}. Bereg et al.~\cite{BeregEtAl12} introduced the version with axis-aligned boxes, \BCC{}. They showed that it is NP-hard, and they gave a polynomial-time $O(\log\OPT(R,B))$-approximation. There is no PTAS unless $\mathrm{P}=\mathrm{NP}$~\cite{Shanjani20,CardinalEtAl21}, and it is open whether a constant-factor approximation exists~\cite{CardinalEtAl21}. For fixed $k$, trying all $k$-tuples of the $O(n^{2d})$ combinatorially different boxes takes $n^{O(dk)}$ time. In the plane, the algorithm of Fernández Goycoolea et al.~\cite[Corollary~3]{FernandezEtAl26} for the weighted union of $k$ boxes, with weight $1$ on blue points and $-1$ on red points, takes $O_k(n^{2k})$ time.

Boxes are natural when every coordinate is a measured variable. Then $k$ boxes that cover one class and avoid the other describe that class by $k$ rules, each a range condition per variable, without false positives. Such rules appear in the logical analysis of data~\cite{BorosEtAl00}, in decision sets~\cite{LakkarajuEtAl16}, and in the maximum box problem~\cite{EcksteinEtAl02}. Read as clustering, it groups the blue points into $k$ box-shaped clusters, as in explainable clustering~\cite{DasguptaEtAl20}, with the red points as obstacles~\cite{TungHouHan01} or cannot-link constraints~\cite{WagstaffEtAl01}.

Several relatives of \BCC{} are W[1]-hard with respect to the number of objects: stabbing rectangles with lines or hyperplanes chosen from a given set~\cite{DomSikdar08,DomFellowsRosamond09}, separating red from blue points with lines~\cite{BonnetGiannopoulosLampis19}, geometric red-blue set cover~\cite{AshokKolaySaurabh17}, and selecting $k$ boxes that maximize the total weight of the points in their union or in their symmetric difference~\cite{HerreraPerezLantero26}. In the plane, Marx~\cite{Marx05} showed that finding $k$ disjoint unit squares or unit disks among given ones, and covering points with $k$ freely placed axis-parallel unit squares, are W[1]-hard. Reductions of this kind are now usually made from \textsc{Grid Tiling}~\cite{Marx07,CyganEtAl15}. On the positive side, separating red from blue points by few axis-parallel lines~\cite{KratschEtAl21} and covering points by the boundaries of $k$ freely placed rectangles~\cite{KunduEtAl26} are fixed-parameter tractable in the plane.

In the plane, \BCC{} amounts to partitioning the blue points into cliques of the graph that joins two of them when their bounding box contains no red point, as Bereg et al.~\cite{BeregEtAl12} observed. Equivalently, it is the $k$-coloring problem for the complement, which for points in general position is a witness rectangle graph~\cite{AronovDulieuHurtado14}, also studied as an incompatibility graph in data mining~\cite{BorosRiccaSpinelli26}. This equivalence follows from the Helly-type property of Lemma~\ref{lem:helly}.

\paragraph{Our results} To our knowledge, it was open whether the dependence on $k$ can be removed from the exponent of $n$. We show that this would imply $\mathrm{FPT}=\mathrm{W[1]}$: \BCC{} in the plane is W[1]-complete parameterized by the number $k$ of boxes, even for points with integer coordinates in general position. Moreover, an $f(k)\,n^{o(k)}$-time algorithm, for a computable $f$, would give a $g(k')\,N^{o(k')}$-time algorithm for \textsc{Clique} (Theorem~\ref{thm:hard}); Section~\ref{sec:prelim} discusses why we assume that none exists. The proof, in Section~\ref{sec:planehard}, is a reduction from \textsc{Grid Tiling} that uses $32r$ boxes for an $r\times r$ grid. Boros, Ricca, and Spinelli~\cite[Theorem~4]{BorosRiccaSpinelli26} proved that every incompatibility graph has a realization in general position in the same dimension. We give an explicit integer version for planar instances. It uses one point per blue point and three per red point, takes $O(n\log n)$ comparisons, and keeps the sets of blue points that fit in a box, so the optimum does not change (Lemma~\ref{lem:genpos}). Three points per red point are needed in the worst case. This matters because, as Bereg et al.~\cite{BeregEtAl12} observed, a perturbation may change the covers. Lifting the planar instances gives the same result in every fixed dimension $d\ge3$, even for integer points no two of which share a coordinate on any axis (Corollary~\ref{cor:highdim}).

To our knowledge, Theorem~\ref{thm:hard} is the first parameterized hardness result for planar \BCC{} with respect to the number of freely placed boxes. Together with Corollary~\ref{cor:highdim}, it shows that, under this assumption, in every fixed dimension $d\ge2$, the brute-force $n^{O(dk)}$ algorithm is optimal up to the constant in the exponent. Under the $k\times k$ Clique Hypothesis, we also rule out $2^{o(k\log k)}\,n^{O(1)}$-time algorithms on instances with $O(k^4)$ points, matching brute force up to a constant factor in the exponent (Corollary~\ref{cor:kxk}). Knowing the optimum up to one box does not help either. The hardness survives when the input comes with a cover by $k+1$ boxes and with $k$ blue points no two of which fit in a box without red points (Corollary~\ref{cor:gap}).

The dimension has to be fixed in Corollary~\ref{cor:highdim}: if $d$ is part of the input, then \BCC{} is NP-hard already for $k=2$ (for $k=1$ it is enough to check whether the bounding box of $B$ contains a red point). This also follows from the hardness of finding a two-term DNF formula consistent with given positive and negative examples, shown by Pitt and Valiant~\cite{PittValiant88}, since a box meets $\{0,1\}^d$ in the points that satisfy a conjunction of literals. A direct reduction is short. It is NP-complete to decide whether a finite set splits into two parts that contain no member of a given family $\mathcal{F}$ of two- and three-element subsets~\cite[SP4]{GareyJohnson79}. Elements that lie in no member of $\mathcal{F}$ can go to either part, so we remove them, and we make the remaining elements the blue points. We use one axis for each pair $(T,v)$ such that $v\in T\in\mathcal{F}$, on which $v$ has coordinate $0$ and the other blue points have coordinate $1$. Every $T\in\mathcal{F}$ gives a red point with coordinate $0$ on its axes and $1$ elsewhere. The bounding box of a set of blue points contains the red point of $T$ if and only if the set includes $T$. Hence two boxes suffice if and only if the set splits.

Since \BCC{} is the special case of the maximum-weight union of $k$ boxes with weight $1$ on blue points, $-1$ on red points, and threshold $|B|$, Theorem~\ref{thm:hard} also shows that problem W[1]-hard. It was proved in~\cite{HerreraPerezLantero26} by a reduction with $2r$ boxes that does not give instances of this special form. We say nothing about the symmetric difference of $k$ boxes, the subject of~\cite{HerreraPerezLantero26}.

 Our reduction rests on a planar fact: a set of blue points fits in a box without red points if and only if every two of them do (Lemma~\ref{lem:helly}). Hence we describe each gadget by which pairs of its points can share a box, and Lemma~\ref{lem:helly} turns statements about pairs into statements about boxes.

In NP-hardness proofs for covering problems, a gadget often stores a single bit, as a cycle of points that the objects can cover in one of two ways. We need gadgets that store one of $q$ values. The main difficulty is that a box may grow in every direction as long as it avoids the red points, so the gadgets have to control every possible growth. Our main gadget, the \emph{selector}, is a closed curve of blue points surrounded by red points. Four boxes can cover its blue points only if each of them contains one of four consecutive windows of the curve, and the windows can be rotated in a prescribed number of ways. This rotation is the stored value.

A box of a selector can be extended to cover a far point on a given line if and only if the rotation is at most, or at least, a threshold that the line determines. These far points encode the constraints of \textsc{Grid Tiling}. Red points placed between the selectors make sure that every blue point outside the selectors can be covered only in this way.

The paper is organized as follows. In Section~\ref{sec:prelim}, we give the notation and recall the Helly-type property. In Section~\ref{sec:planehard}, we prove Theorem~\ref{thm:hard} and Corollaries~\ref{cor:highdim}, \ref{cor:gap} and~\ref{cor:kxk}. We show membership in W[1], give an overview of the reduction, study a selector, build the instance, prove its correctness, and remove repeated coordinates. We conclude in Section~\ref{sec:conclusion}.

\section{Notation and definitions}\label{sec:prelim}

 We follow the textbook~\cite{CyganEtAl15}. A problem with parameter $k$ is \emph{fixed-parameter tractable} (FPT) if every instance $I$ can be decided in $f(k)\,|I|^{O(1)}$ time for a computable function $f$. Here $n=|R|+|B|$, and $|I|$ denotes the binary encoding length of the instance. A parameterized reduction runs in such time and bounds the new parameter by a function of the old one. Problems to which every problem of the class W[1] reduces in this way are W[1]-hard, and they are not FPT unless $\mathrm{FPT}=\mathrm{W[1]}$. Running-time lower bounds usually assume the Exponential Time Hypothesis (ETH)~\cite{ImpagliazzoPaturiZane01}, which two recent $2^{o(n)}$-time algorithms for 3-SAT~\cite{OpenAI26,Anthropic26} would refute. These algorithms do not by themselves refute $\mathrm{FPT}\ne\mathrm{W[1]}$~\cite{KunduEtAl26b}. We assume that \textsc{Clique} with $N$ vertices and clique size $k'$ has no $g(k')\,N^{o(k')}$-time algorithm for any computable $g$. This follows from the $k\times k$ Clique Hypothesis~\cite{Szeider26}, which ETH implies and the refutation of the fine-grained $k$-Clique Hypothesis~\cite{VassilevskaWilliamsZamir26} leaves intact: \emph{$t\times t$ \textsc{Clique}}, finding a clique with one vertex per row in a graph on $\{1,\dots,t\}^2$, has no $2^{o(t\log t)}$-time algorithm.

We write $[q]=\{1,\dots,q\}$, and similarly $[r]$ and $[Q]$; these integers are defined in Section~\ref{sec:planehard}. Given a point $p$ of the plane, let $p_x$ and $p_y$ be its $x$- and $y$-coordinates. The \emph{bounding box} $\bb(P)$ of a finite set $P$ is the product of the smallest closed intervals that contain the coordinates of its points. Note that a box contains $P$ if and only if it contains $\bb(P)$. A \emph{cover} of an instance is a family $\calA$ of $k$ boxes such that $B\subseteq\bigcup\calA$ and no box of $\calA$ contains a point of $R$. Since boxes are closed, we may push a side of a box outward within the open gap that precedes the next input coordinate, without changing the input points in the box. For the same reason, a bounding box can be enlarged to a box with the same input points even if some of its intervals have length zero, so we treat bounding boxes as boxes. Bereg et al.~\cite{BeregEtAl12} use open boxes, which gives the same problem: an open box contains $P$ if and only if it contains $\bb(P)$, and a closed box without red points can be enlarged slightly to an open one.

 We say that a set of points in $\R^d$ is in \emph{general position} if no two of its points share a coordinate on any axis. In the plane, this means that no two of them share an $x$-coordinate or a $y$-coordinate. This is weaker than the usual notion, which also excludes, for instance, three collinear points, and it is the only one we use. Our instances have many repeated coordinates until Lemma~\ref{lem:genpos} removes them.

 We say that two blue points $p$ and $p'$ are \emph{compatible} if $\bb(\{p,p'\})$ contains no red point, and \emph{incompatible} otherwise. We use the same words for any two points of the plane. The following lemma is the Helly-type property mentioned in Section~\ref{sec:intro}. It was observed by Bereg et al.~\cite[Section~3]{BeregEtAl12}, who used it to show that \BCC{} in the plane is a clique partition problem.

\begin{lemma}\label{lem:helly}
Let $P$ be a nonempty finite set of points in the plane. Then $\bb(P)$ is the union of the bounding boxes $\bb(\{p,p'\})$ over all $p,p'\in P$, where $p=p'$ is allowed. As a consequence, if $P$ contains no red point, then $P$ is contained in a box that contains no red point if and only if every two distinct points of $P$ are compatible.
\end{lemma}

For the first statement, given $z\in\bb(P)$, take $p,p'\in P$ with $p_x\le z_x\le p'_x$. If $z_y$ lies between $p_y$ and $p'_y$, then $z\in\bb(\{p,p'\})$. Otherwise, say $p_y,p'_y>z_y$, and take $p''\in P$ with $p''_y\le z_y$; then $z$ lies in $\bb(\{p,p''\})$ if $p''_x\ge z_x$, and in $\bb(\{p',p''\})$ otherwise. The case $p_y,p'_y<z_y$ is symmetric. The second statement follows, because a box contains $P$ if and only if it contains $\bb(P)$, and $\bb(\{p,p\})=\{p\}$ contains no red point for $p\in P$.

Lemma~\ref{lem:helly} fails in $\R^3$. For example, the blue points $(1,0,0)$, $(0,1,0)$ and $(0,0,1)$ are pairwise compatible with respect to the red point $(1/2,1/2,1/2)$, but their bounding box $[0,1]^3$ contains it. So we prove hardness in the plane and lift the instances to higher dimensions (Section~\ref{sec:prooftheorem}).

In all figures, blue points are drawn as hollow circles and red points as small solid dots.

\section{Parameterized Hardness}\label{sec:planehard}

In this section, we prove Theorem~\ref{thm:hard} and Corollaries~\ref{cor:highdim}, \ref{cor:gap} and~\ref{cor:kxk}. The work is in the reduction from \textsc{Grid Tiling}, the usual starting point for W[1]-hardness proofs of geometric problems.

\subsection{Membership in W[1] and overview of the reduction}\label{sec:overview}

The following proposition gives the membership part of Theorem~\ref{thm:hard} and Corollary~\ref{cor:highdim}.

\begin{proposition}\label{prop:membership}
For every fixed $d\ge1$, \BCC{} in $\R^d$, parameterized by $k$, is in W[1].
\end{proposition}

\begin{proof}
We use the characterization of W[1] by tail-nondeterministic programs~\cite{ChenFlumGrohe05,FlumGrohe06}: a problem is in W[1] if a nondeterministic random-access machine decides it with a deterministic polynomial-time phase followed by at most $f(k)$ steps, of which at most $f(k)$ guess numbers bounded by a polynomial in the size of the input. The deterministic phase first replaces the coordinates on each axis by their ranks among the distinct values on that axis, so that equal coordinates stay equal, which keeps the problem. Every box can be replaced by one with the same input points whose sides lie halfway between two consecutive ranks, or beyond all of them. The deterministic phase computes these $O(n)$ values along each axis, together with $d$-dimensional prefix sums of the red and of the blue points over the grid they induce. The machine then guesses $2dk$ of these values, the sides of $k$ boxes, and checks that on every axis each box has its lower side below its upper side. No input point lies on a side, and the sides cut the space into at most $(2k+1)^d$ regions. A region inside the union must contain no red point, and one outside it no blue point; each test takes $2^d$ lookups.
\end{proof}

For hardness, we reduce from the following problem.

\begin{framedbox}
\textsc{Grid Tiling}\\[3pt]
\textbf{Input:} Integers $r,q\ge2$ and sets $S_{i,j}\subseteq[q]^2$ for $i,j\in[r]$.\\
\textbf{Parameter:} $r$.\\
\textbf{Question:} Are there $a_1,\dots,a_r,b_1,\dots,b_r\in[q]$ such that $(a_j,b_i)\in S_{i,j}$ for all $i,j\in[r]$?
\end{framedbox}

\begin{figure}[p]
\centering\includegraphics[height=0.77\textheight, page = 1]{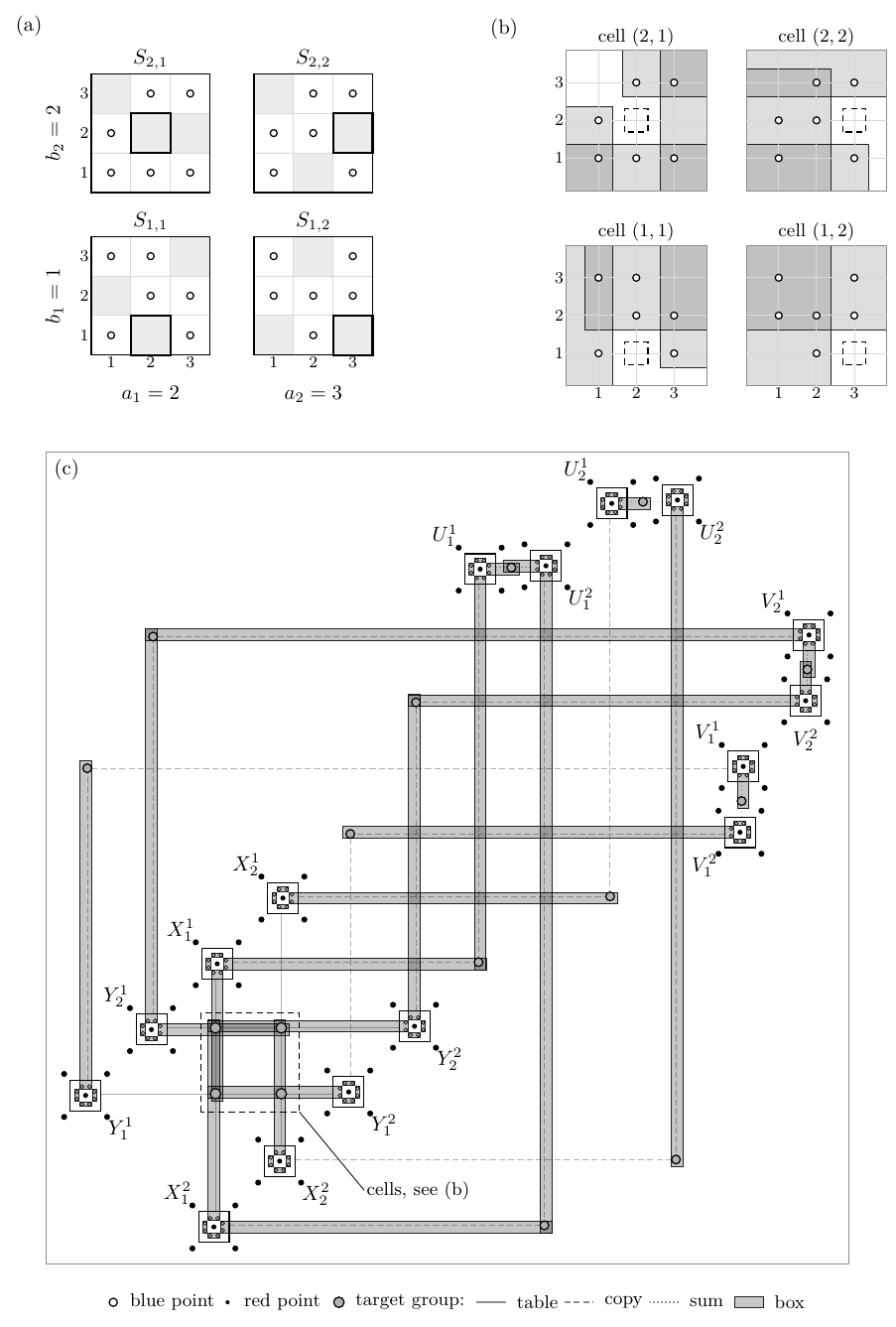}
\caption{The reduction for $r=2$ and $q=3$. (a)~An instance of \textsc{Grid Tiling}: allowed pairs are shaded, forbidden pairs have hollow circles, and the solution $(a_1,a_2)=(2,3)$, $(b_1,b_2)=(1,2)$ is framed. (b)~The table targets of the instance in~(c), enlarged, one for each forbidden pair in~(a): the target of $(a,b)\notin S_{i,j}$ lies where $\lambda^{\downarrow}_{X^1_j}(a+1)$ meets $\lambda^{\rightarrow}_{Y^1_i}(\omega_2+b+1)$. The gray boxes of $X^1_j$, $X^2_j$, $Y^1_i$, $Y^2_i$ enter from above, below, the left, and the right; none reaches the pair of the solution (dashed square). (c)~The constructed instance, slots at their true positions and selectors drawn schematically as squares with their controls (hollow), red points (filled), and corner guards; partner guards are omitted. Gray circles are groups of targets, joined to the selectors that aim at them. With the values of the solution in~(a) (proof of Lemma~\ref{lem:planecorrect}), each box is stretched to the targets whose condition holds for it, which gives a cover by $32r=64$ boxes (gray): four per selector, one per window, each drawn around two controls of the ring; $24$ of them leave their selectors.}\label{fig:layout}
\end{figure}

We think of $i$ as a row and $j$ as a column of an $r\times r$ grid, and of $(a_j,b_i)$ as the pair chosen in cell $(i,j)$: as in the usual formulation~\cite{CyganEtAl15}, pairs chosen in a column share their first coordinate, and pairs in a row their second. Figure~\ref{fig:layout}(a) shows an instance with $r=2$ and $q=3$, each $S_{i,j}$ drawn as a table. We may assume that $q$ is at most the number of pairs in the input, because a value that occurs in no pair cannot be chosen, and renaming the remaining first coordinates by their ranks, and likewise the second ones, keeps the solutions. If this leaves $q\le1$, we solve the instance directly and output a fixed yes- or no-instance. Marx~\cite{Marx07} introduced \textsc{Grid Tiling}. The standard polynomial-time reduction from \textsc{Clique}~\cite[proof of Theorem~14.28]{CyganEtAl15} gives an instance with $r=k'$ and $q=N$. So \textsc{Grid Tiling} is W[1]-hard, and an $f(r)\,q^{o(r)}$ algorithm gives a $g(k')\,N^{o(k')}$ one for \textsc{Clique}.

We now describe the reduction informally. The details are in Sections~\ref{sec:selector} to~\ref{sec:proofplane}. Each column and each row receives four groups of points called \emph{selectors}. A selector has $4Q$ blue points, its \emph{controls}, placed along a closed curve, and red points around them. Four boxes without red points that cover the controls split them in one of exactly $Q$ ways, indexed by a \emph{phase} $\varphi\in\{0,\dots,Q-1\}$. A few extra blue points forbid all but $q$ consecutive phases, and the position of the phase among them is the \emph{value} of the selector, a number in $[q]$. All other blue points, the \emph{targets}, lie far from the selectors. When a target lies on a suitable vertical or horizontal line through a selector, one of the four boxes of the selector can be extended to cover it exactly when the phase is at most, or at least, a threshold fixed by the line. We then say that the selector \emph{aims at} the target. Red guards between the selectors ensure that only selectors that aim at a target can cover it, so a target aimed at by several selectors can be covered exactly when at least one of their inequalities holds.

Column $j$ has selectors $X^1_j,X^2_j,U^1_j,U^2_j$ with values $x^1_j,x^2_j,u^1_j,u^2_j$, and row $i$ has selectors $Y^1_i,Y^2_i,V^1_i,V^2_i$ with values $y^1_i,y^2_i,v^1_i,v^2_i$. Values always carry the superscript $1$ or $2$, which coordinates never do. Some targets impose
\begin{equation}\label{eq:logic}
u^1_j\le x^1_j,\quad u^2_j\le x^2_j,\quad u^1_j+u^2_j\ge q+1,\qquad y^1_i\le v^1_i,\quad y^2_i\le v^2_i,\quad v^1_i+v^2_i\le q+1.
\end{equation}
Then $x^1_j+x^2_j\ge q+1$ and $y^1_i+y^2_i\le q+1$, so the sets
\[
I_j=\{q+1-x^2_j,\dots,x^1_j\},\qquad J_i=\{y^1_i,\dots,q+1-y^2_i\}
\]
are nonempty. These intervals carry the solution. For every cell $(i,j)$ and every forbidden pair $(a,b)\in[q]^2\setminus S_{i,j}$, we add a target aimed at by $X^1_j$, $X^2_j$, $Y^1_i$, $Y^2_i$, which can be covered exactly when
\begin{equation}\label{eq:table}
x^1_j\le a-1\quad\text{or}\quad x^2_j\le q-a\quad\text{or}\quad y^1_i\ge b+1\quad\text{or}\quad y^2_i\ge q+2-b,
\end{equation}
that is, when $a\notin I_j$ or $b\notin J_i$. For instance, for $q=3$ the target of a forbidden pair $(2,1)$ can be covered when $x^1_j\le1$, $x^2_j\le1$, or $y^1_i\ge2$ (the fourth condition, $y^2_i\ge4$, never holds), that is, when $2\notin I_j$ or $1\notin J_i$. So all these targets can be covered simultaneously if and only if $I_j\times J_i\subseteq S_{i,j}$ for every cell, and then any $a_j\in I_j$ and $b_i\in J_i$ solve the instance. Conversely, a solution is realized with $I_j=\{a_j\}$ and $J_i=\{b_i\}$. Figure~\ref{fig:layout}(b) shows the table targets of the instance of Figure~\ref{fig:layout}(a), and Figure~\ref{fig:layout}(c) shows the selectors of all columns and rows around them, and a cover by $32r$ boxes.

The selectors $U^1_j,U^2_j,V^1_i,V^2_i$ are needed for the following reason. Since $X^1_j$ and $X^2_j$ aim at the same targets, they lie one above the other, and a target of both lies between them: $X^1_j$ reaches it from above and $X^2_j$ from below. Such conditions only give upper bounds, as in~\eqref{eq:table}, while $x^1_j+x^2_j\ge q+1$ asks for a lower bound on one of the two values. The selectors $U^1_j,U^2_j$ aim at their common targets from the side, which gives lower bounds, and copy targets tie them to $X^1_j,X^2_j$. Rows are similar.

In~\cite{HerreraPerezLantero26} a value is the width of a box held in place by heavy weights. Here only red points constrain a box, so a value is the phase of a selector. Checking a forbidden pair through one point that one of four objects must reach goes back to the tester gadgets of Marx~\cite[proof of Theorem~5]{Marx05}. Here, however, the targets are reached by boxes that may grow freely, which is why the isolation arguments of Section~\ref{sec:guards} are needed, and each selector serves a whole column or row.

\subsection{The selector}\label{sec:selector}

We now fix one selector and study its covers by four boxes. It helps to think of the controls as $4Q$ beads on a necklace. The red points are placed so that two beads can share a box only if they are close along the necklace (Lemma~\ref{lem:circular}). Four boxes must then take four consecutive quarters of the necklace, and the only freedom left is where the first quarter starts: the phase (Lemma~\ref{lem:windows}).

\begin{figure}[t]
\centering\includegraphics[page=3]{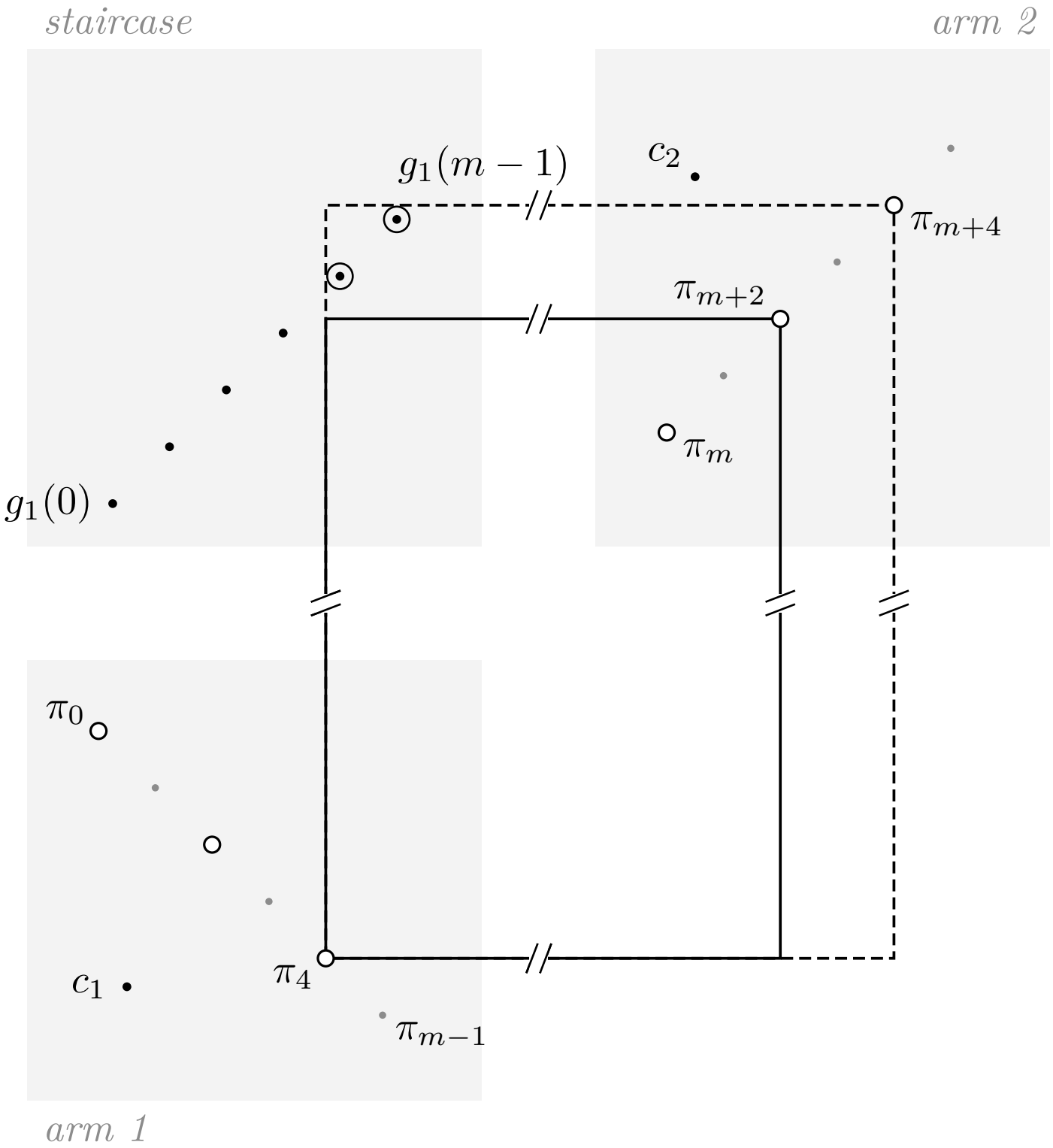}
\caption{The staircase $g_1$ for $Q=3$ and $m=6$. Axis breaks ($/\!/$) preserve coordinate order. The solid box spanned by $\pi_4$ and $\pi_{m+2}$ (cyclic distance $m-2$) contains no red point. The dashed box spanned by $\pi_4$ and $\pi_{m+4}$
(distance $m$) contains the circled red points $g_1(4)$ and $g_1(5)$.}\label{fig:staircase}
\end{figure}

Fix an integer $Q\ge3$ and let $m=2Q$ and $L=100(m+1)$. There are $4m$ \emph{positions}, in four \emph{arms} of $m$ positions each: for $0\le h\le m-1$,
\begin{align*}
\pi_h&=(4h,\,-4h), & \pi_{m+h}&=(L+4h,\,2L+4h),\\
\pi_{2m+h}&=(3L-4h,\,3L+4h), & \pi_{3m+h}&=(2L-4h,\,L-4h).
\end{align*}
Indices are taken modulo $4m$, and $\delta(\tau,\tau')$ denotes the distance between $\tau$ and $\tau'$ along the cycle $0,1,\dots,4m-1,0$. Positions with even index are the \emph{controls}, which are blue points. Positions with odd index are not input points, except for a few that Lemma~\ref{lem:phases} adds. The red points are the \emph{center} $c_0=(3L/2,3L/2)$, the four points
\begin{align*}
c_1&=(2,\,-4m+6), & c_2&=(L+2,\,2L+4m-6),\\
c_3&=(3L-2,\,3L+4m-6), & c_4&=(2L-2,\,L-4m+6),
\end{align*}
and, for $0\le h\le m-1$, the four \emph{staircases}, each a diagonal row of $m$ red points,
\begin{align*}
g_1(h)&=(4h+1,\ 2L+4h-5), & g_2(h)&=(L+4h+1,\ 3L+4h-5),\\
g_3(h)&=(3L-4h-1,\ L-4h+5), & g_4(h)&=(2L-4h-1,\ -4h+5).
\end{align*}
The point $g_1(h)$ takes its $x$-coordinate from arm~1 and its $y$-coordinate from arm~2, so it sits where a box joining the two arms would pass (Figure~\ref{fig:staircase}); $g_2,g_3,g_4$ join arms~2 and~3, 3 and~4, and~4 and~1 in the same way. All coordinates are integers in $[0,3L]\times[-4m+4,3L+4m-4]$, and both ranges are attained. The rotation by $180^\circ$ around $c_0$, $(x,y)\mapsto(3L-x,3L-y)$, maps the selector onto itself, sending $\pi_\tau$ to $\pi_{\tau+2m}$, $g_1,g_2$ to $g_3,g_4$, and $c_1,c_2$ to $c_3,c_4$. We use it to transfer statements about arms~1 and~2 to arms~3 and~4.

In Lemmas~\ref{lem:circular} to~\ref{lem:exits}, compatibility refers only to the red points of one selector. Since $L>8m$, each arm lies in a square of side $4m$ far from the others. We say that a red point is \emph{far} from a box when this separation alone keeps it out. The following lemma shows that the compatibility of two positions depends only on their distance along the cycle.

\begin{lemma}\label{lem:circular}
Two positions $\pi_\tau$ and $\pi_{\tau'}$ are compatible if and only if $\delta(\tau,\tau')\le m-2$.
\end{lemma}

\begin{proof}
Two positions $\pi_h,\pi_{h'}$ of arm~1, with $h<h'$, span $[4h,4h']\times[-4h',-4h]$. The only red point near arm~1 is $c_1$, which lies in this box exactly when $h=0$ and $h'=m-1$, the two ends of the arm, at distance $m-1$. Arm~2 behaves in the same way with $c_2$.

Now let $\pi_h$ be in arm~1 and $\pi_{m+h'}$ in arm~2. Their distance is $m-h+h'$, which is at most $m-2$ exactly when $h'\le h-2$. The box $\bb(\{\pi_h,\pi_{m+h'}\})=[4h,\,L+4h']\times[-4h,\,2L+4h']$ contains $g_1(h'')$ if and only if $h\le h''\le h'+1$; in particular it contains $g_1(h)$ when $h'\ge h-1$. Figure~\ref{fig:staircase} shows both cases. When $h'\le h-2$, we have $h\ge2$ and $h'\le m-3$, and the box contains no point of the staircase; $c_1$ has $x$-coordinate $2<4h$, $c_2$ has $y$-coordinate $2L+4m-6>2L+4h'$, and the other red points are far. Arms~2 and~3 work in the same way with $g_2$, $c_2$, $c_3$, and the other two pairs of consecutive arms follow by the rotation. Finally, the bounding box of a point of arm~1 and one of arm~3, or of arm~2 and arm~4, contains $c_0$, and such points are at distance at least $m+1$.
\end{proof}

\begin{figure}[t]
\centering
\includegraphics[page=2]{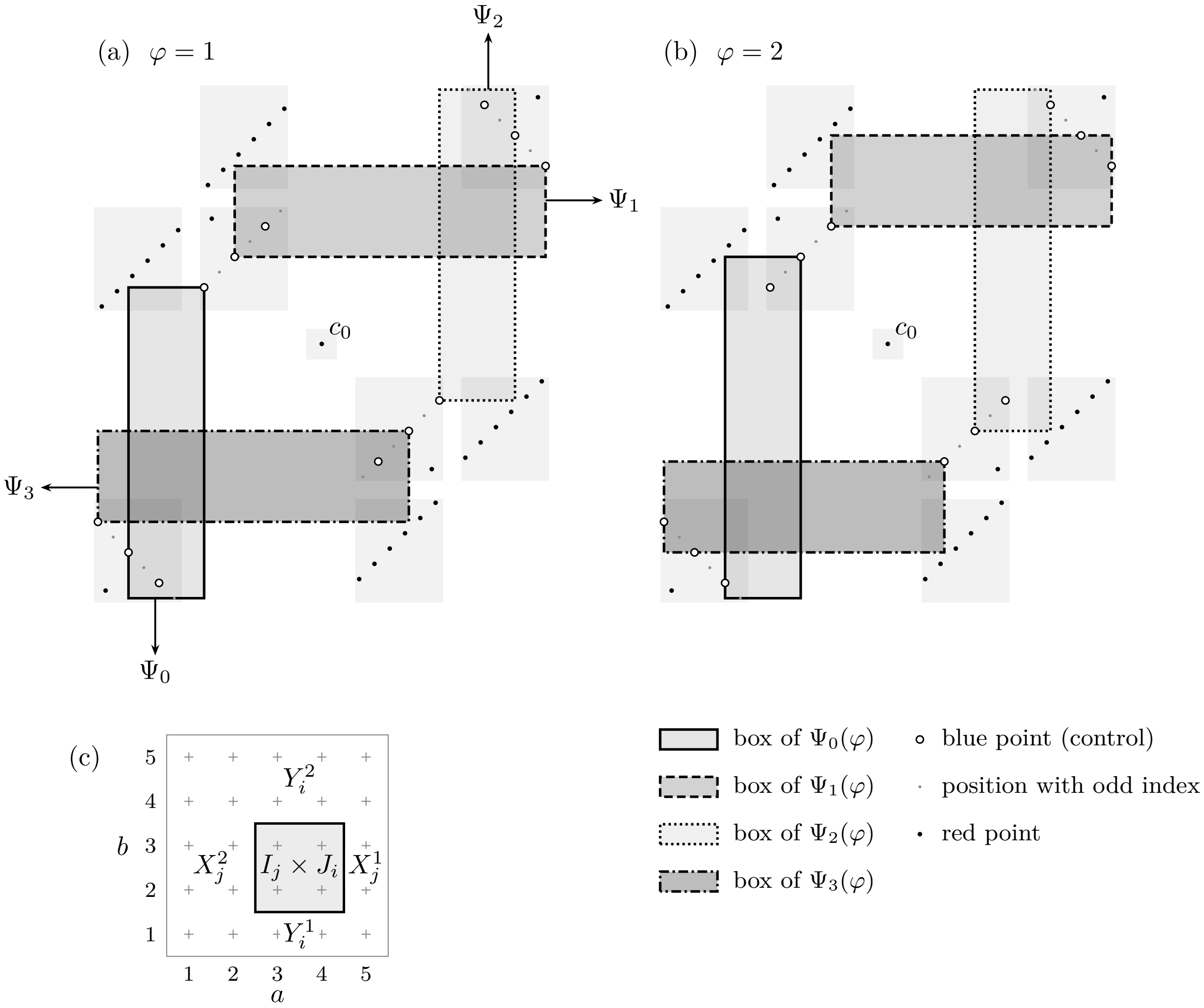}
\caption{(a) A selector with $Q=3$, $m=6$, and $L=700$ at phase $\varphi=1$. Axis breaks preserve coordinate order, and arrows indicate the directions in which the
boxes can grow. (b) The same selector at phase $\varphi=2$, with each window shifted by one control along the cycle.
(c) For $q=5$, $I_j=\{3,4\}$ and $J_i=\{2,3\}$. The four selectors can reach exactly the table targets outside $I_j\times J_i$.}\label{fig:selector}
\end{figure}

For controls this reads as follows: $\pi_{2e}$ and $\pi_{2e'}$ are compatible exactly when $e$ and $e'$ are at distance at most $Q-1$ on the cycle of length $4Q$. For a phase $\varphi\in\{0,\dots,Q-1\}$ and $\ell\in\{0,1,2,3\}$, the \emph{window} $\Psi_\ell(\varphi)$ consists of the $Q$ controls $\pi_{2e}$ with $\varphi+\ell Q\le e\le \varphi+\ell Q+Q-1$, indices of controls being taken modulo $4Q$, and its \emph{arc} consists of all positions $\pi_\tau$ with $2(\varphi+\ell Q)\le \tau\le 2(\varphi+\ell Q)+2Q-2$. Figure~\ref{fig:selector}(a) and~(b) show the windows of two phases. The following lemma shows that the covers of a selector by four boxes are exactly the windows of a phase.

\begin{lemma}\label{lem:windows}
If four boxes without red points cover the controls of a selector, then there is a phase $\varphi$ such that every box contains exactly one of the windows $\Psi_0(\varphi),\dots,\Psi_3(\varphi)$ and no other control. Conversely, for every $\varphi$ the points of each arc are pairwise compatible.
\end{lemma}

\begin{proof}
Let $E$ be the set of indices $e$ of the controls in one box. By Lemma~\ref{lem:circular}, any two indices of $E$ are at distance at most $Q-1$ on the cycle of length $4Q$. We claim that $E$ lies in a set of $Q$ consecutive indices. This is clear if $E$ is empty. Otherwise, fix $e_0\in E$; all indices of $E$ are within $Q-1$ of $e_0$. Take two of them on opposite sides of $e_0$. Going around the cycle through $e_0$ they are at most $2Q-2$ apart, and the other way at least $2Q+2$, so their distance is the sum of their distances to $e_0$, and hence this sum is at most $Q-1$. This proves the claim, so each box contains at most $Q$ controls. The four boxes contain all $4Q$ controls, so each contains exactly $Q$, no control lies in two boxes, and each set $E$ consists of $Q$ consecutive indices. Four disjoint sets of $Q$ consecutive indices that cover the cycle are the windows of a phase. The converse holds because the ends of an arc are at distance $m-2$.
\end{proof}

Every window contains exactly one of the last controls $\pi_{m-2},\pi_{2m-2},\pi_{3m-2},\pi_{4m-2}$ of the arms, and exactly one of the first controls $\pi_0,\pi_m,\pi_{2m},\pi_{3m}$. The controls in each of these two quadruples are pairwise at distance at least $m$, hence incompatible, and in the construction one of the two quadruples will be the \emph{anchors} of the selector. To restrict the phase, we add some odd positions as blue points. The following lemma shows which phases such a point allows.

\begin{lemma}\label{lem:phases}
Let $e\in[Q]$ and $\varphi\in\{0,\dots,Q-1\}$. If $e\not\equiv \varphi\pmod Q$, then $\pi_{2e-1}$ lies in an arc of phase $\varphi$. If $e\equiv \varphi\pmod Q$, then it is incompatible with a control of every window of phase $\varphi$.
\end{lemma}

\begin{proof}
If $e\not\equiv \varphi$, then the controls $\pi_{2e-2}$ and $\pi_{2e}$ are in the same window, and $\pi_{2e-1}$ is in its arc. If $e\equiv \varphi$, then $\pi_{2e}$ starts a window and $\pi_{2e-2}$ ends the previous one. These two windows contain $\pi_{2e+2Q-2}$ and $\pi_{2e-2Q}$, both at distance $m-1$ from $\pi_{2e-1}$, and all controls of the other two windows are at distance at least $m+1$. By Lemma~\ref{lem:circular}, $\pi_{2e-1}$ is incompatible with all these controls.
\end{proof}

Hence, to force the phase into a set $\Phi$, we add $\pi_{2e-1}$ with $e\in[Q]$ and $e\equiv \varphi\pmod Q$ for every $\varphi\notin\Phi$. For $\varphi\in\Phi$ these \emph{phase points} lie in the arcs of phase $\varphi$ and cause no harm.

\subsection{Aiming at targets}\label{sec:exits}

The box of a window can be stretched in one direction, say downward, to reach a far point (arrows in Figure~\ref{fig:selector}(a)). A staircase of red points, here $g_1$, stops it, and how far it gets depends on where the window ends along the arm. The following lemma makes this precise. The box can be extended to cover a far point on the line of threshold $s$ exactly when the phase lies on one side of $s$. Here ``below the selector'' means below all its positions and red points, and similarly for the other directions.

\begin{lemma}\label{lem:exits}
Let $1\le \varphi,s\le Q-1$, and let $p$ be a point such that one of the following holds:
\begin{enumerate}[nosep]
\item[($\downarrow$)] $p_x=8s$ and $p$ is below the selector; let $\ell=0$, and let the \emph{condition} be $\varphi\le s$;
\item[($\rightarrow$)] $p_y=3L+8(s-1)$ and $p$ is to the right of the selector; let $\ell=1$, and let the condition be $\varphi\ge s$;
\item[($\uparrow$)] $p_x=3L-8s$ and $p$ is above the selector; let $\ell=2$, and let the condition be $\varphi\le s$;
\item[($\leftarrow$)] $p_y=-8(s-1)$ and $p$ is to the left of the selector; let $\ell=3$, and let the condition be $\varphi\ge s$.
\end{enumerate}
If the condition holds, then $p$ is compatible with the whole arc of $\Psi_\ell(\varphi)$; otherwise $p$ is incompatible with some control of $\Psi_\ell(\varphi)$. For every $\ell'\ne \ell$, $p$ is incompatible with some control of $\Psi_{\ell'}(\varphi)$.
\end{lemma}

\begin{proof}
The rotation maps $\Psi_\ell(\varphi)$ to $\Psi_{\ell+2}(\varphi)$, so ($\uparrow$) and ($\rightarrow$) follow from ($\downarrow$) and ($\leftarrow$).

($\downarrow$) The arc of $\Psi_0(\varphi)$ consists of the points $(4h,-4h)$ of arm~1 with $2\varphi\le h\le m-1$, and of the points $\pi_{m+h}=(L+4h,2L+4h)$ of arm~2 with $0\le h\le2\varphi-2$, which exist because $\varphi\ge1$. For $\pi_h$ in arm~1, $\bb(\{p,\pi_h\})$ lies in $[8,4m]\times(-\infty,0]$, where there is no red point. For $\pi_{m+h}$ in arm~2, the box $\bb(\{p,\pi_{m+h}\})=[8s,L+4h]\times[p_y,2L+4h]$ contains $g_1(h')$ if and only if $2s\le h'\le h+1$, and the other red points stay out as in Lemma~\ref{lem:circular}. So $p$ is compatible with the whole arc if and only if the largest index $h=2\varphi-2$ satisfies $2\varphi-2<2s-1$, that is, $\varphi\le s$; and $\pi_{m+2\varphi-2}$ is a control. For the other windows: $\Psi_3(\varphi)$ contains $\pi_0$ because $\varphi\ge1$, and $\bb(\{\pi_0,p\})$ contains $c_1$; $\Psi_1(\varphi)$ and $\Psi_2(\varphi)$ contain controls of arm~3, whose bounding boxes with $p$ contain $c_0$.

($\leftarrow$) The arc of $\Psi_3(\varphi)$ consists of the points $\pi_{3m+h}=(2L-4h,L-4h)$ of arm~4 with $2\varphi\le h\le m-1$, and of the points $(4h,-4h)$ of arm~1 with $0\le h\le2\varphi-2$. For $\pi_h$ in arm~1, $\bb(\{p,\pi_h\})$ lies in $(-\infty,4m]\times[-4m+16,0]$, which contains no red point. The box $\bb(\{p,\pi_{3m+h}\})$ contains $g_4(h')$ if and only if $h\le h'\le2s-1$, and no other red point; $c_4$ stays out because $h\ge2$. So $p$ is compatible with the arc if and only if the smallest index $h=2\varphi$ satisfies $2\varphi>2s-1$, that is, $\varphi\ge s$; and $\pi_{3m+2\varphi}$ is a control. The window $\Psi_0(\varphi)$ contains $\pi_m=(L,2L)$, and $\bb(\{\pi_m,p\})$ contains $g_1(0)$; $\Psi_1(\varphi)$ and $\Psi_2(\varphi)$ contain controls of arm~3, whose bounding boxes with $p$ contain $c_0$.
\end{proof}

Lemma~\ref{lem:exits} is the key fact of the reduction. It turns the phase of a selector into a comparison with a threshold, and we choose the threshold by placing a target on the right line.

\paragraph{An example} Let $Q=3$, so that $m=6$ and $L=700$. The controls of arm~1 are $\pi_0=(0,0)$, $\pi_2=(8,-8)$, $\pi_4=(16,-16)$, those of arm~2 are $\pi_6=(700,1400)$, $\pi_8=(708,1408)$, $\pi_{10}=(716,1416)$, and the staircase between the two arms is $g_1(h)=(4h+1,1395+4h)$. The controls $\pi_4$ and $\pi_6$, at distance $2$, are compatible: their bounding box $[16,700]\times[-16,1400]$ would contain $g_1(h'')$ only for $4\le h''\le1$. The controls $\pi_2$ and $\pi_8$, at distance $6>m-2$, are not, because their bounding box $[8,708]\times[-8,1408]$ contains $g_1(2)=(9,1403)$. Now take a target $p=(8,p_y)$ far below the selector, on the south line of threshold $s=1$. With phase $\varphi=1$, the arc of $\Psi_0(1)$ runs from $\pi_2$ to $\pi_6$. Its points of arm~1 span with $p$ boxes inside $[8,20]\times(-\infty,0]$, and the box of $p$ and $\pi_6$ would contain $g_1(h')$ only for $2\le h'\le1$; so the box of this window can be stretched down to $p$. With phase $\varphi=2$, the arc of $\Psi_0(2)$ runs from $\pi_4$ to $\pi_8$, and $\bb(\{p,\pi_8\})=[8,708]\times[p_y,1408]$ contains $g_1(2)=(9,1403)$: the window has moved one control further into arm~2, and the staircase stops it, as Lemma~\ref{lem:exits} predicts for $\varphi=2>s=1$. For either phase, no other window can take $p$; for instance, $\Psi_3(\varphi)$ contains $\pi_0$, and $\bb(\{\pi_0,p\})$ contains $c_1=(2,-18)$.

Consider a selector translated so that its position $\pi_0$ lies at a point $o$, its \emph{reference point}. For a threshold $s$ with $1\le s\le Q-1$, we call the lines
\[
x=o_x+8s,\qquad y=o_y+3L+8(s-1),\qquad x=o_x+3L-8s,\qquad y=o_y-8(s-1)
\]
its \emph{south}, \emph{east}, \emph{north}, and \emph{west lines} of threshold $s$. We say that the selector \emph{aims at} a target that lies on such a line, beyond the selector in that direction, and its condition on the target is the one of Lemma~\ref{lem:exits}: $\varphi\le s$ for south and north lines, $\varphi\ge s$ for east and west lines.

\begin{table}[t]
\centering\small
\begin{tabular}{llllll}
\toprule
selector $Z$ & value & $x$-slot & $y$-slot & offset & shift \\
\midrule
$X^1_j$ & $x^1_j$ & $r+j-1$ & $2r+j-1$ & $\omega_1$ & --- \\
$X^2_j$ & $x^2_j$ & $r+j-1$ & $j-1$ & $\omega_1$ & $x$: $8(q+3)-3L$ \\
$U^1_j$ & $u^1_j$ & $3r+2j-2$ & $5r+j-1$ & $\omega_2$ & --- \\
$U^2_j$ & $u^2_j$ & $3r+2j-1$ & $5r+j-1$ & $\omega_2$ & $y$: $3L+8(2\omega_2+q)$ \\
$Y^1_i$ & $y^1_i$ & $i-1$ & $r+i-1$ & $\omega_2$ & --- \\
$Y^2_i$ & $y^2_i$ & $2r+i-1$ & $r+i-1$ & $\omega_2$ & $y$: $3L+8(2\omega_2+q+1)$ \\
$V^1_i$ & $v^1_i$ & $5r+i-1$ & $3r+2i-1$ & $\omega_1$ & --- \\
$V^2_i$ & $v^2_i$ & $5r+i-1$ & $3r+2i-2$ & $\omega_1$ & $x$: $8(q+4)-3L$ \\
\bottomrule
\end{tabular}
\caption{The selectors of column $j$ and row $i$. A selector in $x$-slot $\sigma$ and $y$-slot $\sigma'$ has reference point $(60L\sigma,\,60L\sigma')$ plus its shift. The anchors of $X^1_j,X^2_j,V^1_i,V^2_i$ are the last controls of the arms, and those of the other selectors the first controls.}\label{tab:selectors}
\end{table}

\subsection{The construction}\label{sec:construction}

Let $(r,q,(S_{i,j}))$ be an instance of \textsc{Grid Tiling}. We set
\[
Q=4q+16,\qquad m=2Q,\qquad L=100(m+1),\qquad \omega_1=2,\qquad \omega_2=Q-q-4.
\]
Every selector has an \emph{offset} $\omega\in\{\omega_1,\omega_2\}$; its phase points restrict its phase to $\{\omega+1,\dots,\omega+q\}$, and its value is the phase minus $\omega$. A condition $\varphi\le s$ thus means value${}\le s-\omega$, and $\varphi\ge s$ means value${}\ge s-\omega$. All thresholds below and all admissible phases lie in $\{1,\dots,Q-1\}$. Apart from this, the proof uses only $Q\ge q+8$ (Section~\ref{sec:guards}), so $Q=4q+16$ is just a convenient choice.

For $\sigma\in\{0,\dots,6r-1\}$, the $x$-\emph{slot} $\sigma$ is a vertical band with reference $x$-coordinate $60L\sigma$, and the $y$-slot $\sigma$ is a horizontal band with reference $y$-coordinate $60L\sigma$. For instance, the column selectors $X^1_j,X^2_j$ use the $x$-slots $r,\dots,2r-1$, and the row selectors $Y^1_i,Y^2_i$ the $y$-slots $r,\dots,2r-1$; the table targets will lie in the square that these slots form. Table~\ref{tab:selectors} assigns slots to the selectors. Two selectors share a slot only in the four \emph{pairs} $(X^1_j,X^2_j)$ and $(V^1_i,V^2_i)$, which share an $x$-slot, and $(Y^1_i,Y^2_i)$ and $(U^1_j,U^2_j)$, which share a $y$-slot; the second selector of each pair is shifted along the shared axis. A selector $Z$ consists of its controls, red and phase points, translated so that its reference point is $o_Z$.

 We write $\lambda^{\downarrow}_Z(s)$, $\lambda^{\rightarrow}_Z(s)$, $\lambda^{\uparrow}_Z(s)$, and $\lambda^{\leftarrow}_Z(s)$ for the south, east, north, and west lines of threshold $s$ of a selector $Z$; the arrow shows the direction in which a box of $Z$ grows to reach a target on the line. The targets are the following blue points.
\begin{itemize}[nosep]
\item \emph{Table.} For $i,j\in[r]$ and $(a,b)\in[q]^2\setminus S_{i,j}$, the point $\lambda^{\downarrow}_{X^1_j}(a+1)\cap\lambda^{\rightarrow}_{Y^1_i}(\omega_2+b+1)$, which also lies on $\lambda^{\uparrow}_{X^2_j}(q+2-a)$ and on $\lambda^{\leftarrow}_{Y^2_i}(\omega_2+q+2-b)$.
\item \emph{Copies.} For $j\in[r]$ and $2\le t\le q$, the points $\lambda^{\downarrow}_{U^1_j}(\omega_2+t-1)\cap\lambda^{\rightarrow}_{X^1_j}(t+2)$ and $\lambda^{\downarrow}_{U^2_j}(\omega_2+t-1)\cap\lambda^{\rightarrow}_{X^2_j}(t+2)$; for $i\in[r]$ and $2\le t\le q$, the points $\lambda^{\uparrow}_{Y^1_i}(\omega_2+t-1)\cap\lambda^{\leftarrow}_{V^1_i}(t+2)$ and $\lambda^{\uparrow}_{Y^2_i}(\omega_2+t-1)\cap\lambda^{\leftarrow}_{V^2_i}(t+2)$.
\item \emph{Sums.} For $j\in[r]$ and $2\le t\le q$, the point of $\lambda^{\rightarrow}_{U^1_j}(\omega_2+t)$ whose $x$-coordinate is halfway between those of $o_{U^1_j}$ and $o_{U^2_j}$, which also lies on $\lambda^{\leftarrow}_{U^2_j}(\omega_2+q+2-t)$; for $i\in[r]$ and $2\le t\le q$, the point of $\lambda^{\downarrow}_{V^1_i}(t+1)$ whose $y$-coordinate is halfway between those of $o_{V^1_i}$ and $o_{V^2_i}$, which also lies on $\lambda^{\uparrow}_{V^2_i}(q+3-t)$.
\end{itemize}
Note that a target lies on its second line because of the shifts. For instance, $\lambda^{\uparrow}_{X^2_j}(q+2-a)$ is the line $x=(o_{X^2_j})_x+3L-8(q+2-a)=(o_{X^1_j})_x+8(a+1)$. By the order of the slots, every target lies beyond each of its selectors in the direction of the line, so these selectors aim at it (Figure~\ref{fig:layout}). Table~\ref{tab:targets} summarizes the targets, the selectors aiming at them, and the conditions they impose.

\begin{table}[t]
\centering\small
\renewcommand{\arraystretch}{1.15}
\begin{tabular}{@{}>{\raggedright}p{2.2cm}>{\raggedright}p{5.5cm}>{\raggedright}p{4.4cm}>{\raggedright\arraybackslash}p{3.6cm}@{}}
\toprule
target & aimed at by (direction, threshold) & covered if & all targets of the family impose \\
\midrule
table $(i,j,a,b)$ & $X^1_j\ (\downarrow,\,a+1)$, $X^2_j\ (\uparrow,\,q+2-a)$, $Y^1_i\ (\rightarrow,\,\omega_2+b+1)$, $Y^2_i\ (\leftarrow,\,\omega_2+q+2-b)$ & \eqref{eq:table} & $I_j\times J_i\subseteq S_{i,j}$ \\
column copy $(j,t)$ & $U^1_j\ (\downarrow,\,\omega_2+t-1)$, $X^1_j\ (\rightarrow,\,t+2)$ & $u^1_j\le t-1$ or $x^1_j\ge t$ & $u^1_j\le x^1_j$ \\
row copy $(i,t)$ & $Y^1_i\ (\uparrow,\,\omega_2+t-1)$, $V^1_i\ (\leftarrow,\,t+2)$ & $y^1_i\le t-1$ or $v^1_i\ge t$ & $y^1_i\le v^1_i$ \\
column sum $(j,t)$ & $U^1_j\ (\rightarrow,\,\omega_2+t)$, $U^2_j\ (\leftarrow,\,\omega_2+q+2-t)$ & $u^1_j\ge t$ or $u^2_j\ge q+2-t$ & $u^1_j+u^2_j\ge q+1$ \\
row sum $(i,t)$ & $V^1_i\ (\downarrow,\,t+1)$, $V^2_i\ (\uparrow,\,q+3-t)$ & $v^1_i\le t-1$ or $v^2_i\le q+1-t$ & $v^1_i+v^2_i\le q+1$ \\
\bottomrule
\end{tabular}
\caption{The targets. Here $(a,b)\in[q]^2\setminus S_{i,j}$ and $2\le t\le q$. The copy targets of $U^2_j,X^2_j$ and of $Y^2_i,V^2_i$ are as in the table, with superscript $2$ instead of $1$. Each selector aiming at a target contributes one inequality, and the target can be covered exactly when one of these inequalities holds.}\label{tab:targets}
\end{table}

 A copy target with index $t$ between $U^1_j$ and $X^1_j$ has a condition that holds if and only if $u^1_j\le t-1$ or $x^1_j\ge t$. This holds for all $2\le t\le q$ if and only if $u^1_j\le x^1_j$. Indeed, if $u^1_j>x^1_j$, the index $t=x^1_j+1$ fails, and $2\le t\le q$ because $1\le x^1_j<u^1_j\le q$. The other copies are similar. A column sum target with index $t$ asks for $u^1_j\ge t$ or $u^2_j\ge q+2-t$, which holds for all $t$ if and only if $u^1_j+u^2_j\ge q+1$; otherwise $t=u^1_j+1$ fails, and $t\le q$ because $u^1_j\le q-u^2_j\le q-1$. A row sum target asks for $v^1_i\le t-1$ or $v^2_i\le q+1-t$, which holds for all $t$ if and only if $v^1_i+v^2_i\le q+1$; otherwise $t=v^1_i$ fails, and $t\ge2$ because $v^1_i\ge q+2-v^2_i\ge2$. A table target asks for~\eqref{eq:table}, as in Figure~\ref{fig:selector}(c). Together with Section~\ref{sec:overview}, we conclude: \emph{every target has a condition that holds if and only if~\eqref{eq:logic} holds and $I_j\times J_i\subseteq S_{i,j}$ for all $i,j$}.

\begin{figure}[t]
\centering\includegraphics[scale=0.8,page=4]{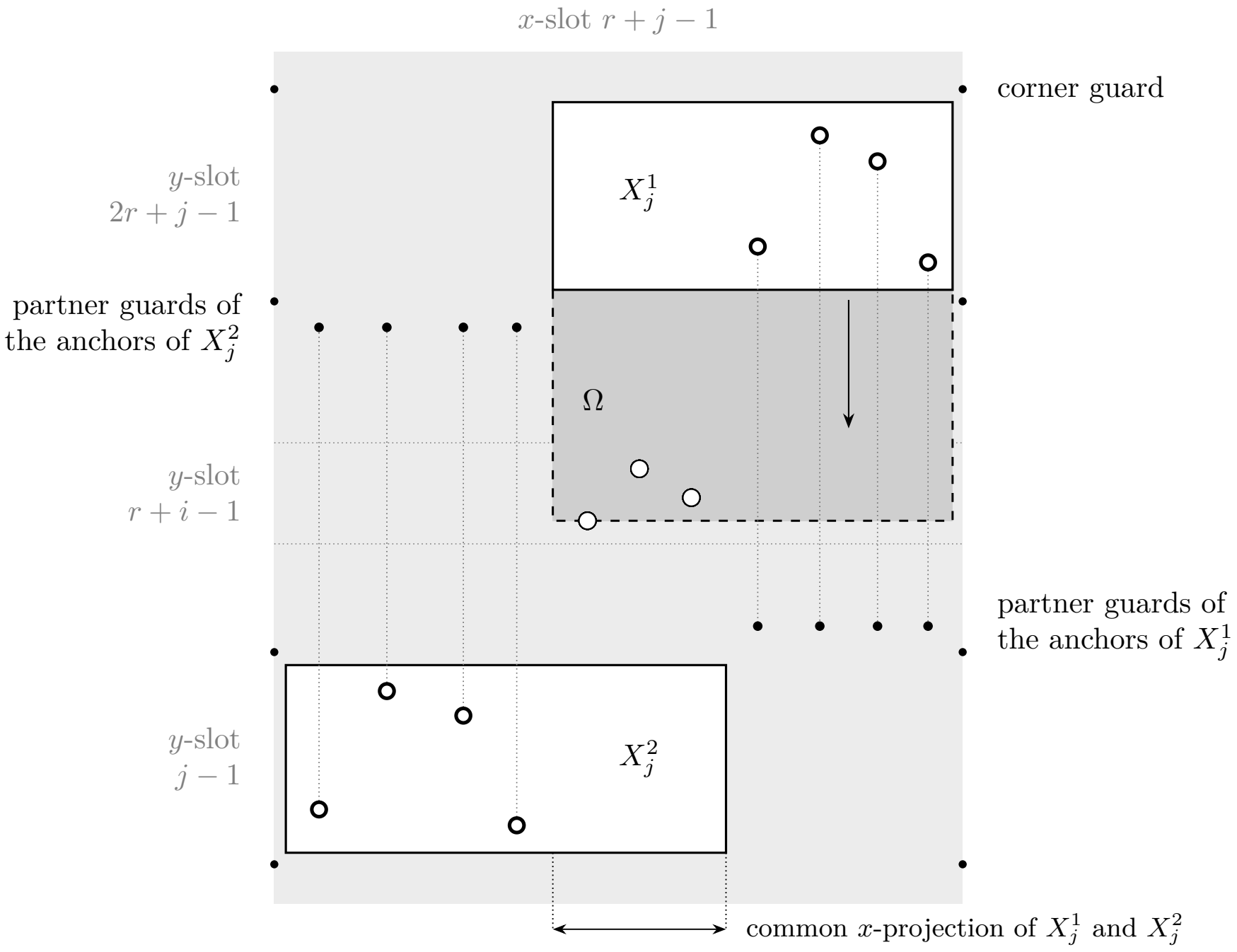}
\caption{Guards of two selectors sharing an $x$-slot (schematic). The anchors of $X_j^2$ (thick circles) and their partner guards lie outside the $x$-projection
of $X_j^1$. The shaded extension of the corridor $\Omega$ contains table targets (thin circles) and no red points.}\label{fig:guards}
\end{figure}

 The \emph{extent} of a slot is the smallest interval that contains the corresponding coordinates of all positions and red points of the selectors in the slot. Relative to its reference point, a selector lies in $[0,3L]\times[-4m+4,3L+4m-4]$, and the shifts have absolute value at most $3L+8m$. Since $12m<L$, the extent of slot $\sigma$ lies in $[60L\sigma-4L,\,60L\sigma+7L]$, and consecutive extents are more than $40L$ apart. For each selector, with extents $[x_{\min},x_{\max}]$ and $[y_{\min},y_{\max}]$ of its two slots, we add the red \emph{corner guards} $(x_{\min}-3,y_{\min}-3)$, $(x_{\min}-3,y_{\max}+3)$, $(x_{\max}+3,y_{\min}-3)$, $(x_{\max}+3,y_{\max}+3)$. For each pair we also add a red \emph{partner guard} for every anchor $w$. It has the coordinate of $w$ on the shared axis and lies just outside the extent of the partner, between the two slots. Concretely, if the pair shares an $x$-slot and $[y_{\min},y_{\max}]$ and $[y'_{\min},y'_{\max}]$ are the $y$-extents of the lower and of the upper selector, the guards are $(w_x,y_{\max}+10)$ for the anchors $w$ of the upper selector and $(w_x,y'_{\min}-10)$ for those of the lower one; pairs that share a $y$-slot are treated in the same way with the axes exchanged (Figure~\ref{fig:guards}). The instance consists of all these points, with $k=32r$: four boxes for each of the $8r$ selectors.

The guards work because of one property of the pairs: \emph{the anchors of each selector of a pair lie outside the projection of its partner on the shared axis}. For instance, in the coordinates of $X^1_j$, its anchors have $x$-coordinates $8(Q-1)$, $L+8(Q-1)$, $3L-8(Q-1)$, $2L-8(Q-1)$, while $X^2_j$ spans $[8(q+3)-3L,\,8(q+3)]$ and its anchors have $x$-coordinates at most $8(q+3)-8(Q-1)<0$. This uses $Q-1>q+3$, and for $V^1_i,V^2_i$, $Q-1>q+4$. For pairs sharing a $y$-slot, the anchors are the first controls, at heights $0,2L,3L,L$, and the property holds by $8(2\omega_2+q)>4m-4$, that is, $Q\ge q+8$.

\subsection{Isolation and corridors}\label{sec:guards}

The corner guards fence each selector in, so that no red-free box contains a point of one selector and an anchor of another in a different slot. The partner guards do the same for the two selectors of a pair, which share a slot. The following lemma proves both, and a similar statement for the targets.

\begin{lemma}\label{lem:isolation}
In the constructed instance:
(a) every two anchors are incompatible;
(b) every control and every phase point of a selector is incompatible with every anchor of every other selector;
(c) every target is incompatible with every anchor of every selector that does not aim at it.
\end{lemma}

\begin{proof}
Recall that the extents of two different $x$-slots are more than $40L$ apart, and so are those of $y$-slots. For a selector $Z$, let $\Gamma_Z$ be the product of the extents of its two slots. It contains all positions and red points of $Z$, and its corner guards are its corners moved outward by $3$ along both axes.

\emph{Fact 1.} Let $p\in \Gamma_Z$, and let $p'$ be a point whose $x$-coordinate is not within $3$ of the $x$-extent of $Z$ and whose $y$-coordinate is not within $3$ of the $y$-extent of $Z$. Then $\bb(\{p,p'\})$ contains the corner guard of $Z$ on the side of $p'$ along both axes.

\emph{Fact 2.} Let $Z$ and $Z^*$ form a pair, let $w$ be an anchor of $Z^*$, and let $p\in \Gamma_Z$. Then $\bb(\{w,p\})$ contains the partner guard at $w$. Indeed, on the shared axis this guard has the coordinate of $w$, and on the other axis it lies strictly between the extents of the slots of $Z$ and $Z^*$, which contain the corresponding coordinates of $p$ and of $w$.

(a) Let $w$ and $w'$ be anchors of selectors $Z$ and $Z'$. If $Z=Z'$, then they are at distance at least $m$ along the cycle, hence incompatible by Lemma~\ref{lem:circular}, which uses only red points of $Z$. If $Z$ and $Z'$ form a pair, then Fact~2 applies with $Z^*=Z'$, its anchor $w'$, and $p=w$. Otherwise $Z$ and $Z'$ share no slot, so both coordinates of $w'$ lie in extents of other slots, more than $40L$ from those of $Z$, and Fact~1 applies with $p=w$ and $p'=w'$.

(b) A control or phase point $p$ of $Z$ lies in $\Gamma_Z$, and an anchor $w$ of $Z'\ne Z$ lies in $\Gamma_{Z'}$. If $Z$ and $Z'$ form a pair, then Fact~2 applies; otherwise Fact~1 applies to $Z'$, with $w$ as $p$ and $p$ as $p'$.

(c) By the definitions of the lines and Table~\ref{tab:selectors}, the coordinates of the targets lie as follows.
\begin{itemize}[nosep]
\item A table target of cell $(i,j)$ has its $x$-coordinate in the extent of the $x$-slot $r+j-1$ and its $y$-coordinate in that of the $y$-slot $r+i-1$.
\item A copy target aimed at by $U^1_j$ and $X^1_j$ has its $x$-coordinate in the extent of the $x$-slot of $U^1_j$ and its $y$-coordinate in that of the $y$-slot of $X^1_j$; a copy target aimed at by $Y^1_i$ and $V^1_i$ has its $x$-coordinate in the extent of the $x$-slot of $Y^1_i$ and its $y$-coordinate in that of the $y$-slot of $V^1_i$. The same holds with superscript $2$, and no other selector uses these slots.
\item A column sum target has its $x$-coordinate halfway between the $x$-slots $3r+2j-2$ and $3r+2j-1$, more than $25L$ from both extents, and its $y$-coordinate in the extent of the $y$-slot $5r+j-1$. A row sum target has its $x$-coordinate in the extent of the $x$-slot $5r+i-1$ and its $y$-coordinate halfway between the $y$-slots $3r+2i-2$ and $3r+2i-1$.
\end{itemize}
In each case, the selectors that use a slot containing a coordinate of the target are exactly the selectors aiming at it. So if $Z$ does not aim at a target $p'$, neither coordinate of $p'$ is within $3$ of an extent of $Z$, and Fact~1 applies with an anchor of $Z$ in the role of $p$.
\end{proof}

Guards could also get in the way of the boxes that must stretch out to their targets. The following lemma shows that they leave free the regions through which boxes reach their targets.

\begin{lemma}\label{lem:corridors}
Let $Z$ be a selector, $D$ a direction, and $\Pi\ne\emptyset$ the set of targets that $Z$ aims at along lines of direction $D$. Let $\Omega$ be the bounding box of the positions and red points of $Z$ and the targets of $\Pi$; it has the same projection as $Z$ on the axis perpendicular to $D$. Then every red point in $\Omega$ is a red point of $Z$. The same holds for the bounding box of the positions and red points of $Z$.
\end{lemma}

\begin{proof}
We give the proof for $D=\downarrow$; for the other directions, exchange the axes, or above and below. The targets of $\Pi$ lie on lines $x=(o_Z)_x+8s$ with $1\le s\le Q-1$, below $Z$, so $\Omega$ is the product of the projection $[(o_Z)_x,\,(o_Z)_x+3L]$ of $Z$ on the $x$-axis and the interval from the lowest target of $\Pi$ to the top of $Z$. Let $\rho\in\Omega$ be a red point that is not a red point of $Z$. Its $x$-coordinate lies in the projection of $Z$, and so in the extent of the $x$-slot of $Z$, more than $40L$ from all other $x$-extents. Hence $\rho$ is not a corner guard, whose $x$-coordinate is $3$ away from an $x$-extent, and not a partner guard of a pair that shares a $y$-slot, whose $x$-coordinate lies in a gap between two $x$-extents. If $\rho$ is a red point of another selector, then that selector uses the $x$-slot of $Z$; if $\rho$ is a partner guard of a pair that shares an $x$-slot, then its $x$-coordinate is that of an anchor of the pair, so the pair uses the $x$-slot of $Z$. In both cases $Z$ shares its $x$-slot with its partner $Z^*$, and $\rho$ is a red point of $Z^*$ or a partner guard of this pair.

In this case $Z$ is $X^1_j$ or $V^1_i$, the upper selector of its pair, and the targets of $\Pi$ are table targets or row sum targets. They lie between the $y$-slots of $Z^*$ and $Z$, more than $10$ above the $y$-extent $[y_{\min},y_{\max}]$ of $Z^*$. So $\Omega$ contains no red point of $Z^*$, and none of the partner guards $(w_x,y_{\max}+10)$ at the anchors $w$ of $Z$. There remain the partner guards $(w_x,y'_{\min}-10)$ at the anchors $w$ of $Z^*$, where $y'_{\min}$ is the bottom of the $y$-extent of $Z$ (Figure~\ref{fig:guards}). Their $y$-coordinate may lie in the range of $\Omega$, but their $x$-coordinate $w_x$ lies outside the projection of $Z$ by the property of pairs. So no such $\rho$ exists.

For the last statement, apply the first paragraph to an axis on which $Z$ does not share its slot.
\end{proof}

\subsection{Correctness of the reduction}\label{sec:proofplane}

The construction takes polynomial time: it has $8r$ selectors with $O(q)$ points each, $O(rq+r^2q^2)$ targets, and integer coordinates of absolute value $O(rL)=O(rq)$.

\begin{lemma}\label{lem:planecorrect}
The instance of \textsc{Grid Tiling} has a solution if and only if the constructed instance has a cover by $32r$ boxes.
\end{lemma}

\begin{proof}
Let $a_j,b_i$ be a solution, and give the selectors the values $x^1_j=u^1_j=a_j$, $x^2_j=u^2_j=q+1-a_j$, $y^1_i=v^1_i=b_i$, and $y^2_i=v^2_i=q+1-b_i$. Then~\eqref{eq:logic} holds and $I_j\times J_i=\{(a_j,b_i)\}\subseteq S_{i,j}$, so every target has a condition that holds; we assign it to a selector whose condition holds. For a selector $Z$ and a window $\Psi_\ell(\varphi)$ of its phase, let $A_{Z,\ell}$ be the bounding box of the arc of $\Psi_\ell(\varphi)$ and of the targets assigned to $Z$ in the direction of $\Psi_\ell(\varphi)$, which is $\downarrow$, $\rightarrow$, $\uparrow$, or $\leftarrow$ for $\ell=0,1,2,3$ (Lemma~\ref{lem:exits}). By Lemma~\ref{lem:helly}, it is enough that these points are pairwise compatible. The targets lie on lines of $Z$ within its projection, so $A_{Z,\ell}$ lies in the box $\Omega$ of Lemma~\ref{lem:corridors}, or, if $Z$ aims at no target in this direction, in the bounding box of the positions and red points of $Z$; by that lemma, only the red points of $Z$ matter. Two points of the arc are compatible by Lemma~\ref{lem:windows}, a point of the arc and a target by Lemma~\ref{lem:exits}, and two targets because their bounding box lies beyond $Z$. The arcs contain the phase points (Lemma~\ref{lem:phases}), so the $32r$ boxes $A_{Z,\ell}$ cover all blue points (Figure~\ref{fig:layout}).

Conversely, let $\calA$ be a cover by $32r$ boxes. By Lemma~\ref{lem:isolation}(a), each box contains at most one of the $32r$ anchors; since all $32r$ anchors are covered, each box contains exactly one, and we assign the box to the selector of its anchor. By Lemma~\ref{lem:isolation}(b), the controls and phase points of a selector $Z$ lie in its four boxes, so by Lemmas~\ref{lem:windows} and~\ref{lem:phases} these boxes contain the four windows of an admissible phase. By Lemma~\ref{lem:isolation}(c), a target lies in a box of a selector that aims at it. This box contains a whole window, so by Lemma~\ref{lem:exits} it is the window in the direction of the line, and the condition holds. Hence~\eqref{eq:logic} holds and $I_j\times J_i\subseteq S_{i,j}$ for all $i,j$, and any $a_j\in I_j$, $b_i\in J_i$ form a solution.
\end{proof}

\subsection{General position and proofs of the main results}\label{sec:prooftheorem}

The constructed instance has many points with a common coordinate. Boros, Ricca, and Spinelli~\cite[Theorem~4]{BorosRiccaSpinelli26} proved that every incompatibility graph has a realization in general position in the same dimension. We need an explicit integer version, and in the plane we can even preserve, for each red point, the pairs of blue points that it separates, using three copies of it.

\begin{lemma}\label{lem:genpos}
Let $(R,B)$ be an instance in the plane, and $n=|R|+|B|$. With $O(n\log n)$ comparisons one can map each blue point $p$ to a point $\tilde p$, and each red point $\rho$ to three points $\rho^-,\rho^0,\rho^+$, all in $\{1,\dots,|B|+3|R|\}^2$ and with distinct coordinates on each axis, so that for every red point $\rho$ and all distinct blue points $p,p'$,
\[
\rho\in\bb(\{p,p'\})\quad\Longleftrightarrow\quad\{\rho^-,\rho^0,\rho^+\}\cap\bb(\{\tilde p,\tilde p'\})\ne\emptyset.
\]
In particular, the same sets of blue points fit in a box without red points before and after the map.
\end{lemma}

\begin{figure}[t]
\centering
\includegraphics[width=0.8\textwidth,page=5]{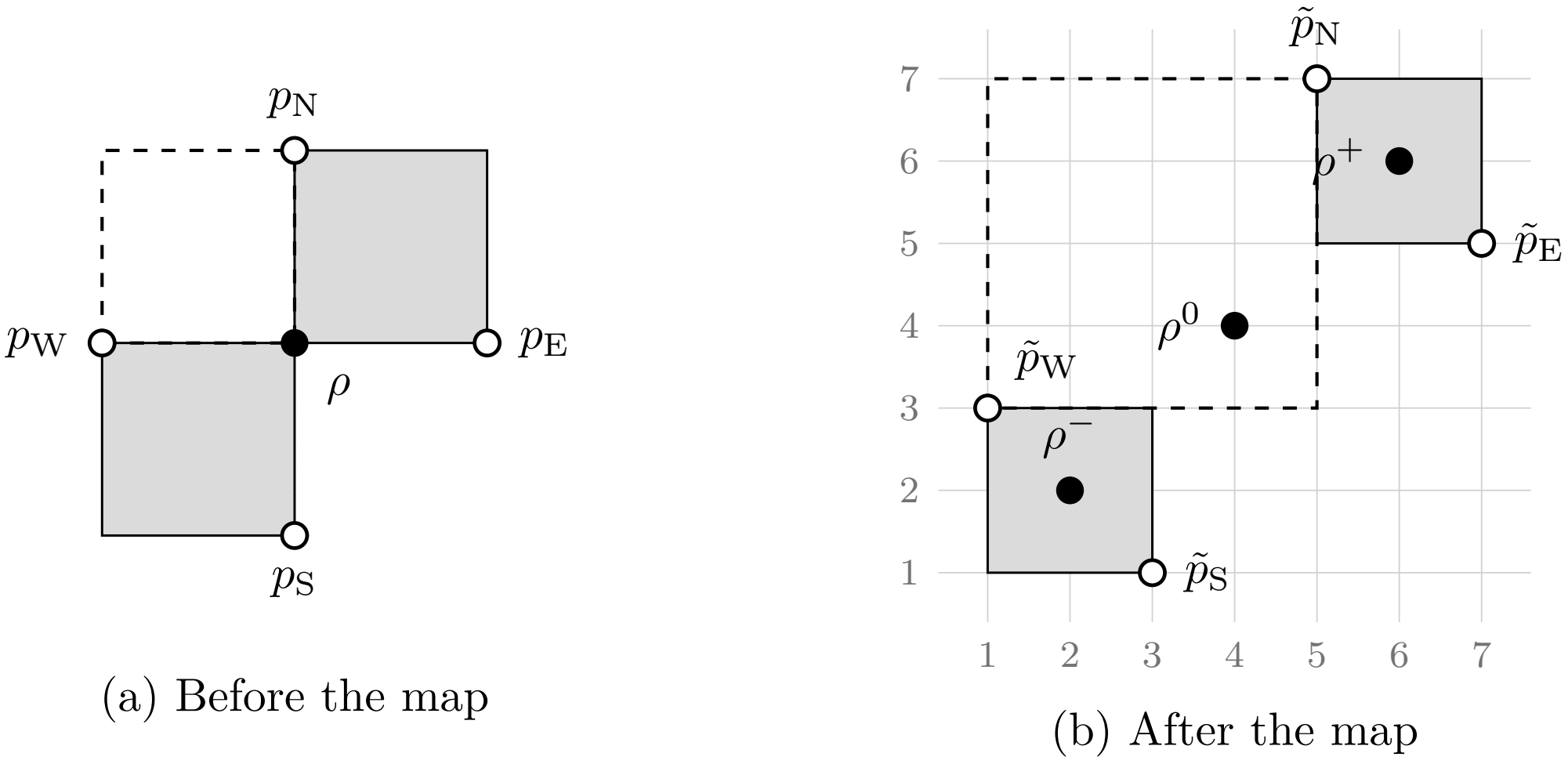}
\caption{Lemma~\ref{lem:genpos} on the instance discussed after its proof. (a)~The red point $\rho$ lies in the bounding box of every pair of blue points. (b)~After the map, the copies $\rho^-,\rho^0,\rho^+$ lie on an increasing diagonal; a blue point with the abscissa of $\rho$ falls between $\rho^-$ and $\rho^+$ in the new $x$-order, below or above $\rho^0$ according to its ordinate, and likewise on the other axis. The box of $\tilde p_{\mathrm N}$ and $\tilde p_{\mathrm E}$ contains $\rho^+$, the box of $\tilde p_{\mathrm S}$ and $\tilde p_{\mathrm W}$ contains $\rho^-$, and the dashed box of $\tilde p_{\mathrm N}$ and $\tilde p_{\mathrm W}$ contains $\rho^0$, as do the boxes of the other three pairs.}
\label{fig:genpos}
\end{figure}

\begin{proof}
Create a token of type $0$ for each blue point and one token of each type $-,0,+$ for each red point, and order the types as $-<0<+$. The new $x$-coordinates are the ranks of the tokens in the lexicographic order of the keys $(x,\mathrm{type},y)$, and the new $y$-coordinates are their ranks for the keys $(y,\mathrm{type},x)$, where $x$ and $y$ are the original coordinates of the point of the token. Since the original points are distinct, both orders are strict, and two sorts give the bounds. Figure~\ref{fig:genpos} shows the result on a small instance.

If an original coordinate of $\rho$ lies strictly outside the corresponding interval of $\bb(\{p,p'\})$, the three tokens of $\rho$ stay outside on that axis, because the keys compare the original coordinate first. Suppose now that $\rho\in\bb(\{p,p'\})$. If this box is a vertical segment, then $p_x=p'_x=\rho_x$ and, as the colors are disjoint, $\rho_y$ lies strictly between $p_y$ and $p'_y$; so $\rho^0$ lies between $\tilde p$ and $\tilde p'$ in the new $x$-order, and also in the new $y$-order. The horizontal case is symmetric. If $\rho$ lies in the interior of the box, any token works. If it lies in the relative interior of a side, it shares a coordinate with one of $p,p'$ and lies strictly inside the interval of the other axis; we use $\rho^+$ if the shared coordinate is the lower end of its interval and $\rho^-$ if it is the upper end. Finally, if $\rho$ is a corner of the box (Figure~\ref{fig:genpos}), then, as the colors are disjoint, we may write $p=(\rho_x,\rho_y+a)$ and $p'=(\rho_x+b,\rho_y)$ with $ab\ne0$. We use $\rho^+$ if $a,b>0$ and $\rho^-$ if $a,b<0$. If $a>0>b$, then $\rho^0$ precedes $\tilde p$ in the new $x$-order and follows $\tilde p'$ in the new $y$-order, which places it between the two blue points on both axes; if $a<0<b$, both comparisons reverse. This proves the equivalence. Lemma~\ref{lem:helly} extends it from pairs to all sets of blue points, and a single blue point fits in a box without red points in both instances.
\end{proof}

Three copies are needed in the worst case. The red point $(0,0)$ makes the blue points $(\pm1,0)$ and $(0,\pm1)$ pairwise incompatible. In any instance in general position with the same compatible pairs, order these four blue points by their $x$-coordinates: each of the three pairs of consecutive ones needs a red point with $x$-coordinate strictly between them, and these three open intervals are disjoint.

\begin{theorem}\label{thm:hard}
\BCC{} in the plane is W[1]-complete parameterized by the number $k$ of boxes, even for integer points in general position. Moreover, if it admits an $f(k)\,n^{o(k)}$-time algorithm for some computable $f$, then \textsc{Clique} admits a $g(k')\,N^{o(k')}$-time algorithm for some computable $g$.
\end{theorem}

\begin{proof}
Membership in W[1] is Proposition~\ref{prop:membership}. For hardness in the plane, we build the instance of Section~\ref{sec:construction} and apply Lemma~\ref{lem:genpos}. By Lemma~\ref{lem:planecorrect}, the result has a cover by $k=32r$ boxes if and only if the instance of \textsc{Grid Tiling} has a solution; it has $n=O(r^2q^2)$ integer points in general position and is computed in polynomial time. So \BCC{} in the plane is W[1]-hard. Moreover, an $f(k)\,n^{o(k)}$-time algorithm would solve \textsc{Grid Tiling} in $(rq)^{O(1)}+f(32r)\,(r^2q^2)^{o(r)}=f'(r)\,q^{o(r)}$ time, absorbing $(r^2)^{o(r)}$ into $f'(r)$, and so \textsc{Clique} in $g(k')\,N^{o(k')}$ time (Section~\ref{sec:overview}).
\end{proof}

\begin{corollary}\label{cor:highdim}
For every fixed $d\ge3$, \BCC{} in $\R^d$ is W[1]-complete parameterized by $k$, even for points with integer coordinates no two of which share a coordinate on any axis, and the running-time statement of Theorem~\ref{thm:hard} holds as well. Hence, under the assumption of Section~\ref{sec:prelim}, for every fixed $d\ge2$, the $n^{O(dk)}$ algorithm is optimal up to the constant in the exponent.
\end{corollary}

\begin{proof}
Membership in W[1] is Proposition~\ref{prop:membership}. For hardness, we map every point $(x,y)$ of the planar instance to $(x,y,x,\dots,x)\in\R^d$. The new points have integer coordinates and are in general position, and along the axes $3,\dots,d$ they are ordered as along the first axis. So the bounding box in $\R^d$ of a set of new points contains the image of a red point if and only if the planar bounding box of their preimages contains that red point, and the two instances have the same covers.
\end{proof}

The instances of Theorem~\ref{thm:hard} also come with a lower bound and a cover only one box larger.

\begin{corollary}\label{cor:gap}
\BCC{} in the plane remains W[1]-hard, with the same running-time lower bound, on instances given with $k$ pairwise incompatible blue points and a cover by $k+1$ boxes.
\end{corollary}

\begin{proof}
We use the construction of Section~\ref{sec:construction}, with $k=32r$. The $32r$ anchors are pairwise incompatible (Lemma~\ref{lem:isolation}(a)). Let $A_{k+1}$ be the smallest box whose projections contain the extents of the $x$-slots $r,\dots,2r-1$ and of the $y$-slots $r,\dots,2r-1$. All table targets lie in $A_{k+1}$, and $A_{k+1}$ contains no red point. Indeed, no selector uses both an $x$-slot and a $y$-slot in $\{r,\dots,2r-1\}$, and these slots are consecutive, so every selector, with its red points and corner guards, lies outside one of the two projections of $A_{k+1}$. The partner guards of the pairs $X^1_j,X^2_j$ and $Y^1_i,Y^2_i$ have one coordinate within $10$ of the extent of a slot outside $\{r,\dots,2r-1\}$ on the same axis, and those of the other pairs one coordinate in the extent of a $y$-slot $5r+j-1$ or an $x$-slot $5r+i-1$, so they lie outside $A_{k+1}$ too. Without the table targets, the instance is the one obtained for $S_{i,j}=[q]^2$, so the first part of the proof of Lemma~\ref{lem:planecorrect} with $a_j=b_i=1$ gives $k$ boxes $A_1,\dots,A_k$ that cover all other blue points, and $(A_1,\dots,A_{k+1})$ is a cover. If $A_{k+1}$ contains no blue point, which happens when every $S_{i,j}$ is $[q]^2$, we replace it by a copy of $A_1$. After Lemma~\ref{lem:genpos}, the bounding boxes of the images of the blue points of these $k+1$ boxes contain no red point, by Lemma~\ref{lem:helly}, and the images of the anchors stay pairwise incompatible. For the fixed instances of Section~\ref{sec:overview}, we use $k=1$, the blue points $(0,0)$ and $(2,2)$, the red point $(4,4)$ for a yes-instance or $(1,1)$ for a no-instance, and a box around each blue point.
\end{proof}

\begin{corollary}\label{cor:kxk}
Under the $k\times k$ Clique Hypothesis, \BCC{} in the plane has no $2^{o(k\log k)}\,n^{O(1)}$-time algorithm, even on the instances of Corollary~\ref{cor:gap} with $n=O(k^4)$ points.
\end{corollary}

\begin{proof}
Let $G$ be an instance of $t \times t$ \textsc{Clique} on
$[t] \times [t]$, where $t \geq 2$.
Set $r = q = t$ and $S_{i,i} = \{(a,a) : a \in [t]\}$.
For $i \neq j$, set
\[
S_{i,j} = \{(a,b) \in [t]^2 :
\{(j,a),(i,b)\} \in E(G)\}.
\]
The diagonal cells force $a_i = b_i$ for every $i$.
The remaining cells require precisely that the vertices
$(i,a_i)$ form a clique.
The construction of Corollary~3.12, including the supplied
cover and anchors, gives $k = 32t$ and
$n = O(t^4) = O(k^4)$ in polynomial time.
Thus a $2^{o(k \log k)}n^{O(1)}$-time algorithm would decide
$t \times t$ \textsc{Clique} in $2^{o(t \log t)}$ time,
contradicting the hypothesis.
\end{proof}

\section{Concluding remarks}\label{sec:conclusion}

We showed that \BCC{} is W[1]-complete in every fixed dimension $d\ge2$, and that, under our assumption on \textsc{Clique}, the $n^{O(dk)}$ algorithm is optimal up to the constant in the exponent, even if the optimum is known to be $k$ or $k+1$. The key ingredient is the selector, a ring of blue points whose boxes read a rotation by how far they can be extended. Since our reduction uses $k=32r$ boxes, it says little about that constant; in the plane, the problem can be solved in $O_k(n^{2k})$ time~\cite[Corollary~3]{FernandezEtAl26}.

Other parameters behave differently. The problem is fixed-parameter tractable in the number of red points~\cite{BeregEtAl12} and in the number of blue points, both of which bound $k$ but grow with $q$ in our instances. It is also fixed-parameter tractable when the input points are all the nodes of a grid: more than $2k$ color changes between consecutive columns, or between consecutive rows, rule out a cover, and otherwise merging equal consecutive columns and rows leaves at most $(2k+1)^2$ points. We leave the following questions open.
\begin{itemize}[nosep]
\item For fixed $k$, what is the best exponent of $n$?
\item Which structural parameters, together with $k$, make the problem fixed-parameter tractable?
\item Does \BCC{} admit a constant-factor approximation~\cite{CardinalEtAl21}?
\end{itemize}

\section*{Acknowledgements}

Luis H. Herrera is partially supported by the Initiation in Research Projects Competition, year 2026, code PII26-02, Universidad Tecnol\'ogica Metropolitana, Chile. Pablo P\'erez-Lantero is partially supported by project DICYT 042632PL\_REG, Vicerrector\'ia de Investigaci\'on, Desarrollo e Innovaci\'on USACH (Chile). 

\section*{Declaration of competing interest}

The authors declare that they have no known competing financial interests or personal relationships that could have appeared to influence the work reported in this paper.

\section*{Data availability}

Data sharing is not applicable to this article, as no datasets were generated or analysed. All results are proved in the article.

\section*{Declaration of generative AI and AI-assisted technologies in the manuscript preparation process}

The results were developed through interactions between the authors and Gilberto (a.k.a. ChatGPT) and Claudia (a.k.a. Claude). The paper was written by the authors with assistance from these LLMs.

\bibliographystyle{elsarticle-num}
\bibliography{references}

\end{document}